# Photon-induced ultrafast nonthermal modulation of ferroelectric order in $BaTiO_3$

Zefang Lv,[1] Junxiao Yu,[1] Bimu Yao,[2] Jie Chen,[1] and Runze Li[3,4,*]

[1] *Center for Ultrafast Science and Technology, Key Laboratory for Laser Plasmas (Ministry of Education), Collaborative Innovation Center of IFSA (CICIFSA), School of Physics and Astronomy, Shanghai Jiao Tong University, Shanghai 200240, China*

[2] *State Key Laboratory of Infrared Physics, Shanghai Institute of Technical Physics, Chinese Academy of Sciences, Shanghai 200083, China*

[3] *School of Physical Science and Technology, ShanghaiTech University, Shanghai 201210, China*

[4] *State Key Laboratory of Quantum Functional Materials, ShanghaiTech University, Shanghai 201210, China*

Ultrafast modulation of the ferroelectric order parameter is crucial for understanding exotic properties that are typically inaccessible in equilibrium states and may pave the way for applications in the development of next-generation high-speed optoelectronic devices. Using low-fluence, above-band-gap photoexcitation, we find that the ferroelectric order of $BaTiO_3$ can be effectively modulated by a nonthermal mechanism and that the characteristic timescale is only a few hundred femtoseconds. The fluence-dependent ultrafast polarimetry and reflectometry observations both show a threshold-like feature that provides experimental evidence for a nonthermal phase transition. This study provides an all-optical framework for low-fluence access to metastable optical anisotropy, in which photon-induced modification of the potential-energy landscape provides a plausible microscopic mechanism.

Ferroelectrics underpin technologies ranging from precision actuators [1, 2] and nonvolatile memories [3, 4] to electro-optic modulators [5, 6], owing to their piezoelectric, thermoelectric, magnetoelectric and electro-optic responses. These functions ultimately hinge on controlling the ferroelectric order parameter (Ferroelectric Polarization, FP, $\vec{P}$) [7, 8]. Under equilibrium or quasi-equilibrium conditions, FP can be controlled by applied electric fields [9], temperature variations [10], and mechanical strain or strain gradients [11, 12]. However, these conventional strategies, exemplified by circuit-driven polarization switching, typically operate at least on timescales of hundreds of picoseconds or longer [13], limiting their applicability to next-generation high-speed optoelectronic devices. By contrast, ultrafast optical excitation opens nonequilibrium pathways on femto-to-picosecond timescales. For example, polarization-resolved ultrafast spectroscopy has revealed that photoexcited carriers can drive transient changes in optical anisotropy through electron–phonon coupling and structural dynamics [14]. More broadly, ultrafast excitation provides access to nonequilibrium phase transitions through dynamic pathways that are inaccessible from those in thermal equilibrium conditions [15, 16]. A central question is therefore how ultrafast light pulses can be used to control the ferroelectric order parameter.

Currently, two principal routes to ultrafast control of ferroelectric order have emerged. The first is a resonant approach in which terahertz (THz) or infrared pulses couple directly to a particular phonon mode and steer the ferroelectricity [17, 18]. This approach has been both theoretically and experimentally demonstrated in $SrTiO_3$ and related oxides [18–21]. The second approach, however, is considered a nonresonant one, which injects carriers that nonthermally reshape the potential energy surface (PES), and thereby modify ferroelectric order [22–26]. For example, theory predicts that femtosecond photoexcitation can modify the double-well PES and induce ultrafast polarization dynamics in $BaTiO_3$ [22]. Despite those theoretical studies, direct experimental evidence for this nonthermal ultrafast approach in ferroelectrics has remained scarce, even as the nonthermal mechanism has been demonstrated in nonequilibrium dynamics such as laser-induced melting [27], spin-transfer [28], and Floquet engineering [29].

Here we show that above-band-gap ultrafast optical excitation provides a low-fluence, nonthermal route to modulating the ferroelectric order parameter in in-plane-polarized $BaTiO_3$ (BTO). Ultrafast polarimetry and reflectometry experiments both reveal a threshold-like valley at a fluence of only $0.56 \pm 0.04$ $mJ/cm^2$. The measured observables are proportional to the square of FP magnitude, therefore, such minimum indicates transient suppression of FP and it is attributed to a possible phase transition. The characteristic timescale of FP modulation is $610 \pm 40$ fs, as obtained by decoupling the ultrafast polarimetry measurements on both out-of-plane and in-plane polarized BTO. These results provide experimental evidence for nonthermal sub-picosecond modulation of the ferroelectric order parameter in perovskite BTO.

BTO is an archetypal member of the perovskite family. At room temperature, it is spontaneously ferroelectric because the $Ti^{4+}$ shifts off the center of the $TiO_6$ octahedron along the $c$-axis, creating FP within the $a$-$c$ plane, which is associated with the in-plane optical anisotropy (Fig. 1a and 1b). It is well accepted that the $Ti^{4+}$ ion is subject to a double-well PES along the

[*] Contact author: lirz@shanghaitech.edu.cn

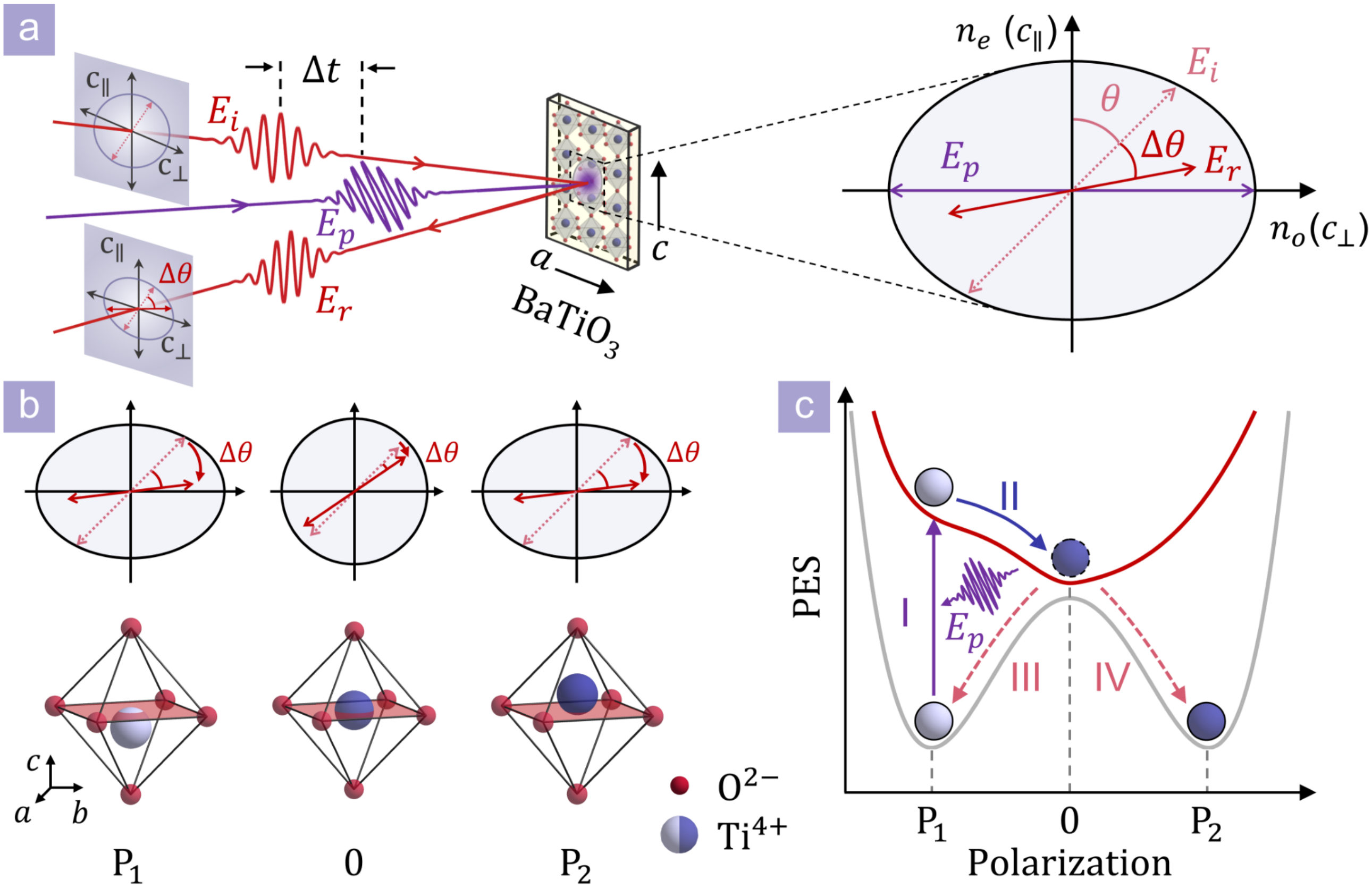

FIG. 1. Schematic of photon-induced ultrafast modulation of the ferroelectric polarization in $BaTiO_3$ and of the ultrafast pump-probe reflectometry and polarimetry scheme. (a) Illustration of the experimental geometry. The optical pump pulse, denoted as $E_p$, perpendicularly impinges onto the specimen, and the incident optical probe pulse, denoted as $E_i$, has a small angle of $\sim 3^\circ$ with respect to it. The BTO-(100) crystals are polarized along the $c$-axis and give rise to in-plane ($a-c$ plane) optical anisotropy, and the directions of the crystal axes are denoted as $a = c_\perp$ and $c = c_\parallel$ (perpendicular to or parallel to the $c$-axis). The birefringent refractive indices due to such optical anisotropy are denoted as $n_o$ and $n_e$, respectively. The probe pulse is linearly polarized and the angle between its electric component and the $c$-axis, is denoted as $\theta$. The modulation of FP, due to ultrafast photon excitations, alters the in-plane optical anisotropy and, eventually, the polarization and magnitude of the incident probe light pulse. Therefore, the modulation of FP is revealed by monitoring the angle-resolved changes in intensity, $\Delta R$, and polarization, $\Delta\theta$, of the reflected probe light pulse, $E_r$, at each delay time, $\Delta t$. The corresponding optical response and FP are depicted in (b). As indicated in (c), the initial FP before ultrafast optical excitation is marked as $P_1$. Upon ultrafast photon excitation, the PES is elevated and reshaped from a double-well to an asymmetric single-well envelope. The $Ti^{4+}$ ion is excited to a high energy state with stationary position (path I). Driven by the photoinduced modification of the PES, the $Ti^{4+}$ ion subsequently moves toward the new potential minimum (path II), resulting in a transient modulation of FP. As the photoexcited system relaxes, the PES gradually recovers its original double-well profile, allowing the $Ti^{4+}$ ion to relax toward either of the two potential minima (paths III and IV). The corresponding FP modulations are revealed by the reflectometry and polarimetry measurements on the reflected optical probe pulse. It should be noted that, because the observable follows $\Delta\theta \propto \Delta n \propto |\vec{P}|^2$ (with $\Delta n$ obtained from angle-resolved $\Delta R$), our readout is even in $P$ and reports the magnitude of ferroelectric order rather than its direction (Supplementary Material, Notes 1–3).

$c$-axis (Fig. 1c). Because there are two minima on the PES, the $Ti^{4+}$ ion may reside at either the upper or lower half of the oxygen octahedron, determining the unit-cell dipole, and thus the macroscopic FP of BTO. Such a double-well PES is common across many perovskite materials [30]. Theoretical studies imply that, upon ultrafast photoexcitation, the nonequilibrium carriers may modify the PES as shown in Fig. 1c. In this picture, the deformation of PES within the light pulse duration can leave with only one possible potential energy minimum and induces the rearrangement of $Ti^{4+}$ ions and thus the phase transition [22]. Because this mechanism arises from direct modification of the PES, it is intrinsically nonresonant and nonthermal, occurs on a femtosecond timescale, and is predicted to require low photon fluences at sub $mJ/cm^2$. The thermal mechanism, by contrast, would require heating toward the Curie temperature of 397 K [10] that is associated with the ferroelectric to paraelectric phase transitions. The nonthermal route is attractive for room temperature devices be-cause of its ultrafast and low threshold nature. However, despite those theoretical studies, a crucial gap remains unfilled: ultrafast nonthermal modulation of FP, via PES deformation, has not yet been experimentally demonstrated. According to the mechanism in Fig. 1c, one would expect threshold-like behaviors while observing the photon-induced FP modulation. Fortunately, FP is associated with optical anisotropy of BTO crystals. Its birefringence, the difference between the ordinary and extraordinary refractive indices ($\Delta n = n_o - n_e$), scales with the square of the FP magnitude, $\Delta n \propto |\vec{P}|^2$ [10, 31, 32]. This relation dominates over the direct optical response of photoexcited carriers under our experimental conditions (Supplementary Material, Notes 1–3). We therefore use $\Delta n \propto |\vec{P}|^2$ as an approximation to track changes in the magnitude of the FP through ultrafast polarimetry and reflectometry (Fig. 1a). Our experiments are conducted on BTO crystals oriented along the (100) direction. The 3.87 eV (320 nm) excitation photon energy exceeds the 3.20 eV band gap of BTO and excites carriers from the $O^{2-}$ 2p derived valence band to the $Ti^{4+}$ 3d derived conduction band [33]. The pump penetration depth and the effective probing depth are estimated to be 31 nm and 26 nm [34], respectively. With differential detection, the measured transient signals reflect pump-induced optical changes in the photoexcited region rather than the static optical response of the unexcited bulk. The in-plane nonthermal ultrafast modulation of FP is revealed by the changes in birefringence that alter both the intensity and polarization of probe light pulses [35]. It is worthy to emphasize that, in our experiments, the observables are sensitive to the magnitude of FP, not the direction of FP.

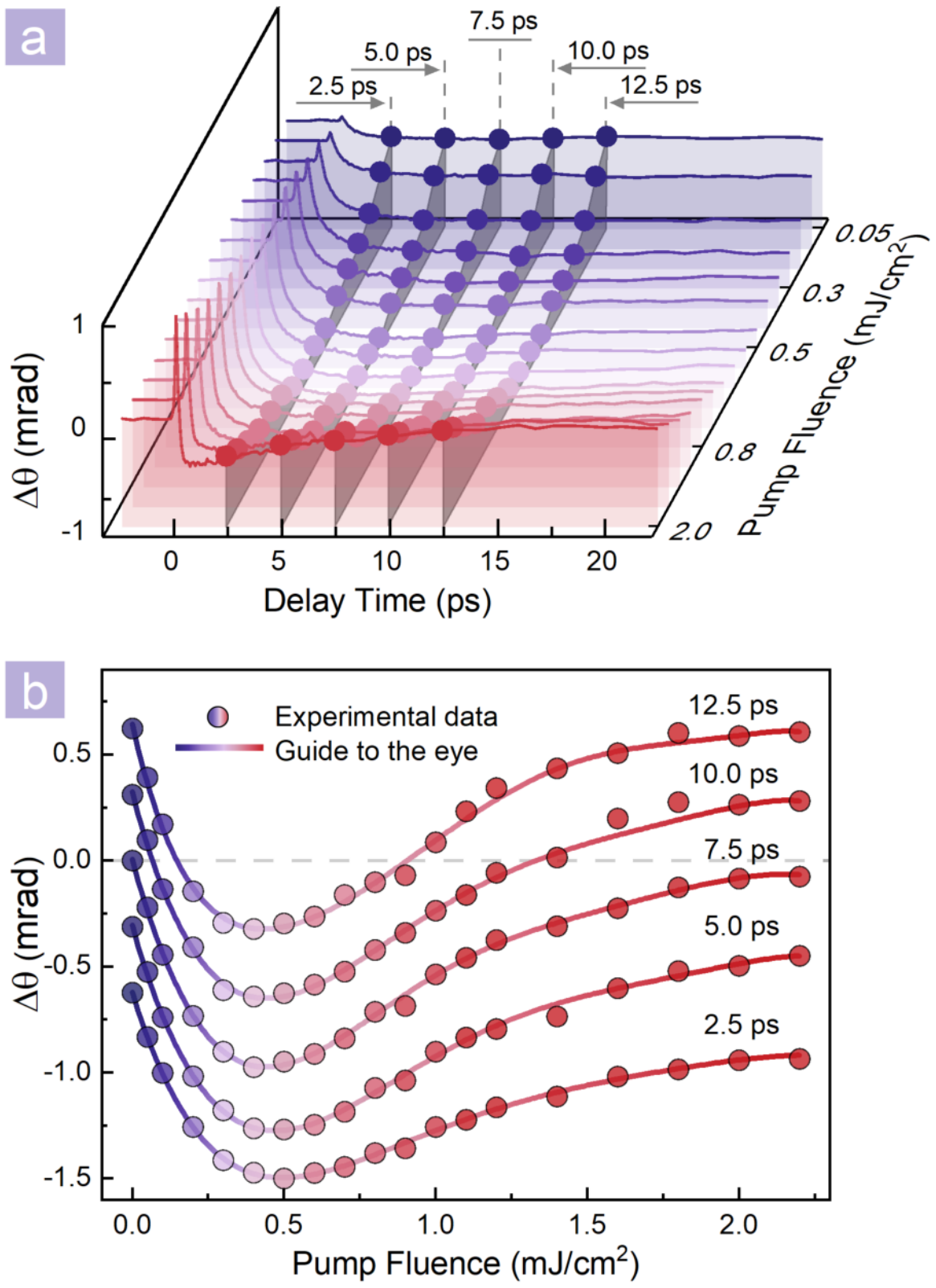

FIG. 2. Ultrafast polarimetry observation of BTO-(100) crystals: time and fluence dependences. (a) The time-dependent in-plane optical anisotropy due to FP modulations is recorded by monitoring the polarization rotation, $\Delta\theta$, of the reflected probe pulses under various pump fluences. Representative data points of a few selected delay times (2.5 ps, 5.0 ps, 7.5 ps, 10.0 ps and 12.5 ps) are highlighted for further analysis. (b) The fluence-dependent polarization rotations are extracted from the selected delay times in (a). The plot at each delay time is vertically offset for clarity. The first data point denotes the static FP prior to photon excitation (no pump). A threshold-like behavior at $0.56 \pm 0.04$ $mJ/cm^2$ is clearly distinguishable.

The ultrafast polarimetry observations are depicted in Fig. 2. In such experiments, the polarization of the pump light pulse is oriented perpendicular to the in-plane FP to minimize direct field-driven coupling. The polarization of the incident probe light pulse is set at an angle of $\theta = 45^\circ$ with respect to the in-plane FP (Fig. 1a) and $\Delta\theta$ is the pump-induced change in the probe polarization angle. Fig. 2a shows $\Delta\theta$ for pump fluences from 0.05 $mJ/cm^2$ to 2.00 $mJ/cm^2$. At each fluence, $\Delta\theta$ follows a rapid change within the initial hundreds of femtoseconds, and nearly stabilizes within a few picoseconds, indicating a quasisteady state of the FP. To further reveal the fluence-dependent properties of $\Delta\theta$, several representative delay times (2.5 ps, 5.0 ps, 7.5 ps, 10.0 ps, and 12.5 ps) are selected to provide the sliced view in Fig. 2b and these plots are offset for clarity. It is interesting to observe a valley-like fluence-dependence with a threshold of $0.56 \pm 0.04$ $mJ/cm^2$ at all representative delay times. As derived in Supplementary Material, Note 2, $\Delta\theta \propto |\vec{P}|^2$. The ultrafast polarimetry measurements thus indicate that, as the pump fluence increases, the in-plane ferroelectric polarization first decreases to a near-zero minimum and then recovers toward its pre-excitation value. Since the probe light pulse spans over $2 \times 10^{11}$ unit cells, we propose that the threshold-like behavior may involve a phase transition, which contributes to the observed magnitude modulation of FP.

To further verify the threshold-like feature in polarimetry observations and obtain a detailed insight into the nonthermal modulation of FP, we conducted ultrafast reflectometry observations that focus on the fluence-dependent evolutions of angle-resolved reflectivity. The in-plane optical anisotropy due to FP modulations is expected to alter the reflected intensities of the probe light. As shown in Fig. 3a, the time-dependent changes in reflectivity indeed exhibit anisotropy while the polarization of probe light parallel ($\theta = 0^\circ$) and perpendicular ($\theta = 90^\circ$) to the FP along $c$-axis. These results indicate that it is necessary to measure angle-resolved reflectivity, which is obtained by rotating the polarization of incident light pulse from $0^\circ$ to $360^\circ$ ($0^\circ < \theta \leq 360^\circ$) and depicted in Fig. 3b. As indicated in Fig. 2b, the threshold-like feature remains unchanged among several representative delay times as long as the crystal maintains its metastable state that persists over tens of picoseconds. Therefore, it is reasonable to use the reflectivity polar plots at 5 ps to investigate nonthermal modulations of FP. In Fig. 3b, the static reflectivity is denoted by $R_0$ and we have chosen the reflectivity at 5 ps after photoexcitation ($R$ @ 5 ps) as a reference to obtain the angle-resolved reflectivity changes ($\Delta R$ @ 5 ps). It is notable that the intensity extrema remain along the $c_{\perp}$-axis and $c_{\parallel}$-axis, indicating no in-plane rotation of the FP (Supplementary Material, Note 4).

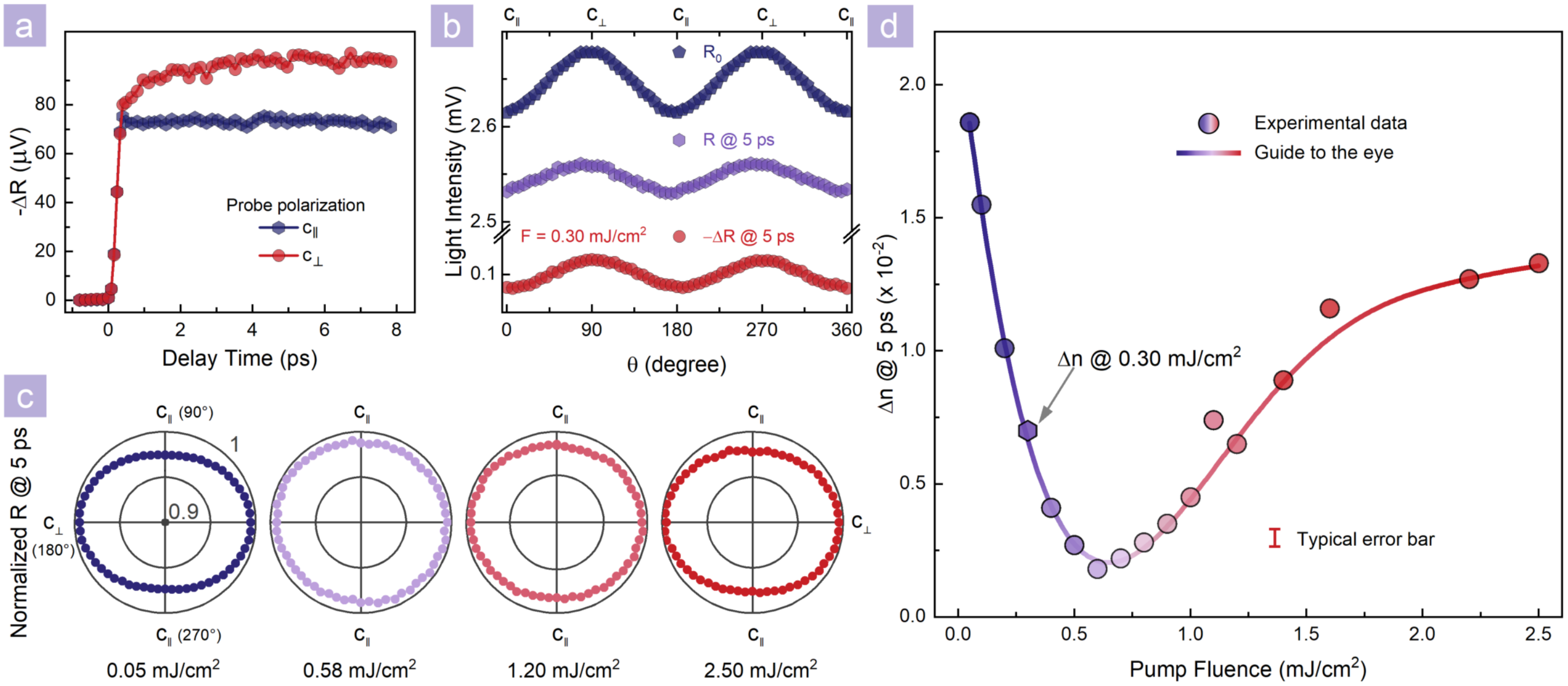

FIG. 3. Ultrafast reflectometry observation of BTO-(100) crystals. (a) Time-dependent reflectivity changes ($\Delta R$) of the incident probe pulse under a representative pump fluence of 0.25 mJ/cm$^2$. The polarization of the incident probe pulse is either parallel to ($c_{\parallel}$) or perpendicular to ($c_{\perp}$) the crystal $c$-axis (FP direction). The one that is parallel to the FP exhibits a smaller change in reflectivity than the perpendicular one, because of the effective mass difference of carriers along the two axes. To further analyze the anisotropy in reflectivity, a series of polar plots is obtained through recording the (time-dependent) optical reflectivity while rotating the polarization of probe pulses. A representative angle-resolved dataset ‘unfolded’ to a line plot is shown in (b), in which the polarization-dependent static reflectivity ($R_0$), reflectivity at 5 ps after time zero ($R$), and the reflectivity change at 5 ps after time zero ($\Delta R = R - R_0$) are depicted. (c) Polar plots with pump fluence varying from 0.05 mJ/cm$^2$ to 2.5 mJ/cm$^2$. The reflectivity at 5 ps after time zero is chosen as illustrative plots to reveal the in-plane anisotropy. The contraction/expansion of the polar plots are clearly distinguishable. The FP-induced optical anisotropy is revealed by extracting the differences in the refractive index, $\Delta n = n_o - n_e$, and its dependence on pump fluence is illustrated in (d). The time-dependent ordinary and extraordinary refractive indices, $n_o$ and $n_e$, are extracted from the polar plots of $R$ by means of numerical fittings to Fresnel equations (Supplementary Material, Note 3). As an example, the 0.30 mJ/cm$^2$ data point (purple hexagon) is derived through fitting the plot in (b) to Fresnel equations. It is clear in (d) that a threshold-like feature at $0.56 \pm 0.04$ mJ/cm$^2$ is observable, which is in excellent agreement with the ultrafast polarimetry observations. Because $\Delta n \propto |\vec{P}|^2$, the threshold fluence ($0.56 \pm 0.04$ mJ/cm$^2$) indicates a critical state of FP ($\vec{P} \approx 0$).

In addition, the fluence-dependent polar plots are illustrated in Fig. 3c. It is obvious that, as the pump fluence increases, the polar plots first contract and then expand, implying a fluence-dependent in-plane optical anisotropy. The observed optical anisotropy is connected to the nonthermal ultrafast modulation of FP. We fit the polar plots with the Fresnel equations to obtain the optical birefringence, $\Delta n = n_o - n_e$. For example, the illustrative data point of 0.30 mJ/cm$^2$ in Fig. 3d is obtained by fitting the unfolded polar plots in Fig. 3b. According to the spontaneous Kerr effect [10, 36], $\Delta n \propto |\vec{P}|^2$, therefore, the threshold-like birefringence changes shown in Fig. 3d further confirm the observations obtained from ultrafast polarimetry. The threshold observed is in excellent agreement with the $0.56 \pm 0.04$ mJ/cm$^2$ threshold revealed by ultrafast polarimetry.

At the threshold fluence, the difference in refractive index is close to zero, therefore, as shown in Fig. 3c, a polar plot around this threshold fluence is a nearly perfect circle. This optical isotropy observed in BTO single crystals indicates that the in-plane FP almost vanishes, which signal a phase transition feature around this threshold and well-below the threshold predicted by thermal mechanism. Here, we focus on the nonresonant and nonthermal modulation of FP at low pump fluences. To reliably investigate the photocarrier-induced modulation of FP, the probe pulse must be sufficiently weak to avoid additional photocarrier generation through multiphoton absorption. Time-resolved second-harmonic generation measurements typically require probe fluences on the or-der of several mJ/cm$^2$ to achieve a sufficient signal-to-noise ratio [26, 37]. Given the relatively low threshold pump fluence observed in our experiments, additional carriers generated by a high-fluence probe pulse may not only perturb the FP dynamics but also compromise the accurate determination of the threshold fluence. We therefore employ ultrafast polarimetry and reflectometry with substantially lower probe fluences to minimize probe-induced perturbations. Moreover, at the threshold fluence of $0.56 \pm 0.04$ mJ/cm$^2$, the estimated equilibrium lattice temperature increases by only approximately 7 K from the ambient temperature of 300 K (Supplementary Material, Note 5), remaining well below the Curie temperature of approximately 397 K, as corroborated by our previous experimental results [38]. Meanwhile, the calculated magnitude of thermal strain is also less than $2 \times 10^{-5}$, one order of magnitude smaller than those used in strain engineering method of FP modulation [39].

Several pathways for ultrafast optical control of FP have been demonstrated or proposed, including direct coupling to terahertz electric fields [17], resonant phonon excitation [21], nonresonant Raman excitation [40], photothermal effects [41], and photocarrier-mediated mechanisms. The latter include screening of long-range Coulomb interactions [42], carrier-induced lattice deformation through the inverse piezoelectric effect [43], and photoinduced modification of interatomic bonding and the PES [22, 23, 26].

Under our experimental conditions, given the above-band-gap excitation process, the small estimated lattice temperature rise, and the pronounced threshold behavior, we consider photocarrier-induced modification of the PES to be a particularly plausible mechanism for the observed modulation of FP (Fig. 1c). In this physical picture, photocarriers may reshape the double-well PES, thereby driving the system toward a new potential minimum and modulating FP. Although the theoretical study [22] employed 800 nm excitation rather than the 320 nm excitation used here, both excitation schemes predominantly induce $O^{2-}$ 2p-to-$Ti^{4+}$ 3d electronic transitions through multiphoton and single-photon absorption, respectively. The underlying physical picture is therefore governed by the generation of photocarriers and their interactions with the lattice rather than a specific excitation wavelength. Nevertheless, the experimentally observed threshold fluence is somewhat larger than the theoretically predicted value [22], therefore, contributions from other photocarrier-mediated mechanisms, including carrier screening [42] and photothermal effects [41], cannot be effectively excluded, and these mechanisms are not necessarily mutually exclusive. Above the threshold fluence, the optical anisotropy increases again with increasing pump fluence, suggesting a partial recovery of the magnitude of FP. This nonmonotonic behavior may reflect a more complex evolution of the PES with increasing photocarrier density, although its microscopic origin remains to be clarified.

In addition to the mechanism of ultrafast nonthermal modulation of FP, one remaining question is the characteristic timescale of such modulation. This is revealed by observing time-dependent polarization rotations of the probe light. It is notable from Fig. 2a that, at each pump fluence, there is a sharp peak immediately following the pump light and reaches its maximum within 70 fs. We attribute this feature to a prompt field-driven contribution (Supplementary Material, Note 6). Because the pump pulse duration is about 35 fs, the corresponding direct modulation of ferroelectricity occurs on a roughly 100 fs timescale. The prompt field-driven contribution is convolved with the nonthermal modulation of FP and makes it difficult to directly obtain the characteristic timescale of nonthermal modulation of FP. To overcome this challenge, we employ a second type of BTO crystal which is oriented in the (001) direction with out-of-plane polarized ferroelectricity. Because our ultrafast polarimetry is primarily sensitive to in-plane polarized FP, this out-of-plane polarized BTO crystal therefore reveals only the electric modulation of FP, under the same pump light excitations as that of the BTO-(100) crystals. As shown in Fig. 4, the subtraction of the BTO-(001) and BTO-(100) observations in the upper plots yields the lower plot which we use to estimate the characteristic timescale of ultrafast modulations of FP. An exponential fit gives a characteristic timescale of $610 \pm 40$ fs, which reflects the ultrafast evolution of the polarization-dependent optical anisotropy associated with the modulation of ferroelectric order. Therefore, we conclude that the ultrafast nonthermal modulation of FP occurs within a sub-picosecond time interval, shedding light on applications for next-generation ultrafast optoelectronic devices.

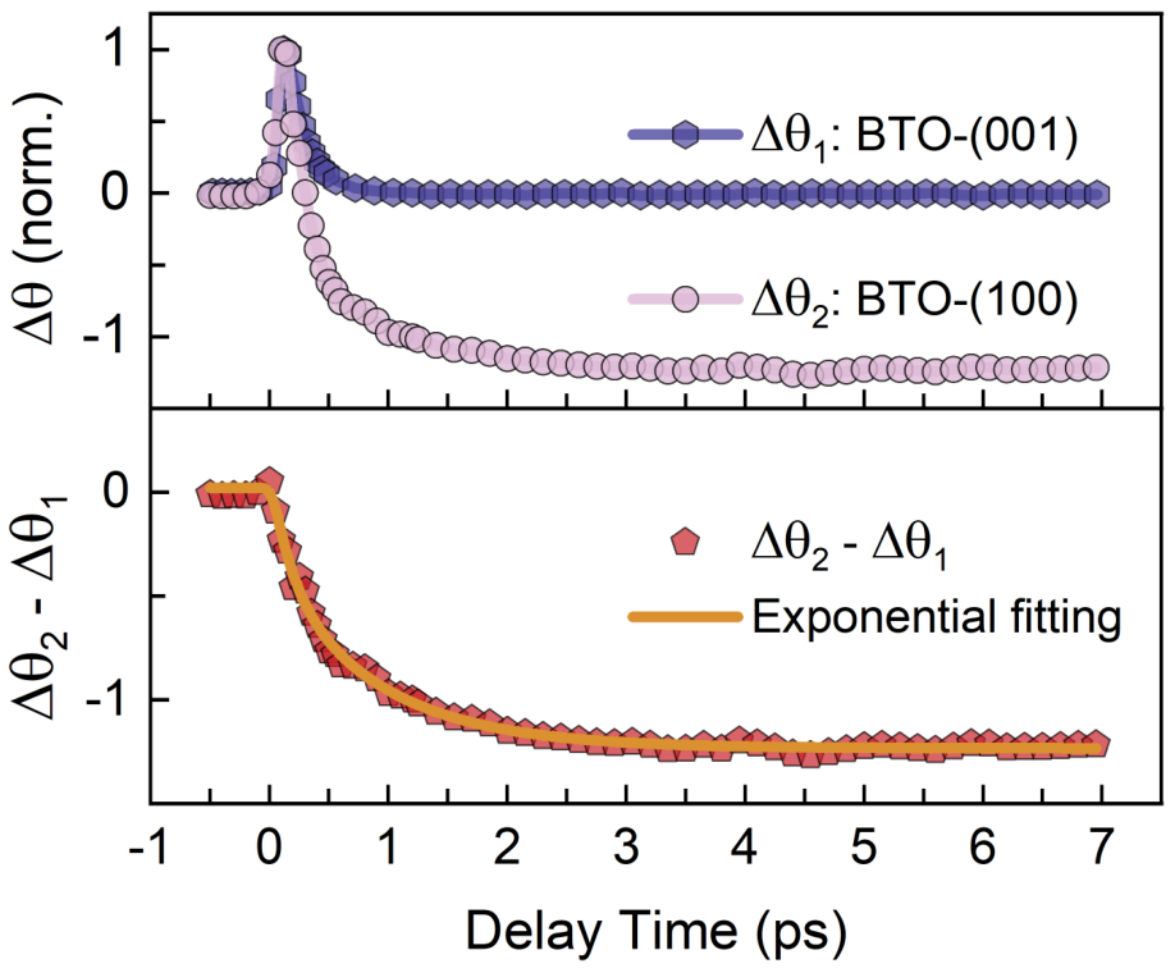

FIG. 4. Characteristic timescale of ultrafast modulation of ferroelectric order. Upper panel: Comparative ultrafast polarimetry observations of BTO-(001) (out-of-plane polarized) and BTO-(100) (in-plane polarized) at F = 0.94 mJ/cm$^2$. Lower panel: The difference signal, $\Delta\theta_2 - \Delta\theta_1$, isolates the in-plane contribution and yields a characteristic timescale of $610 \pm 40$ fs.

In summary, we have investigated photon-induced non-thermal modulations of BTO ferroelectricity by means of ultrafast reflectometry and polarimetry. The experimental results reveal a threshold-like feature that the ferroelectric polarization reaches a minimum under a photoexcitation fluence of $0.56 \pm 0.04$ mJ/cm$^2$, which is explained by a proposed phenomenological model and suggests modulation of ferroelectric order. The $610 \pm 40$ fs characteristic timescale of nonthermal modulation is obtained by decoupling the polarimetry changes of in-plane and out-of-plane polarized BTO. The all-optical nonthermal pathway established here provides a low-fluence framework for accessing metastable optical anisotropy and may open a route to high-speed ferroelectric optoelectronic devices.

## DATA AVAILABILITY

The data that support the findings of this article are available from the contact author upon reasonable request.

## ACKNOWLEDGMENTS

R.L. gratefully acknowledges helpful discussions with Prof. Peter M. Rentzepis. This work was supported by the National Key R&D Program of China under Grant No. 2022YFA1604402, the National Natural Science Foundation of China under Grant No. U23A6002, and the Natural Science Foundation of Shanghai under Grant No. 25ZR1401253.

---

[1] C.-R. Qiu, B. Wang, N. Zhang, S.-J. Zhang, J.-F. Liu, D. Walker, Y. Wang, H. Tian, T. Shrout, Z. Xu, L.-Q. Chen, and F. Li, Nature **577**, 350 (2020).

[2] Y. Liu, Y. Zhou, H.-C. Qin, T.-N. Yang, X. Chen, L. Li, Z.-B. Han, K. Wang, B. Zhang, W.-C. Lu, L.-Q. Chen, J. Bernholc, and Q. Wang, Nat. Mater. **22**, 873 (2023).

[3] V. Garcia and M. Bibes, Nat. Commun. **5**, 4289 (2014).

[4] X. Long, H. Tan, F. Sánchez, I. Fina, and J. Fontcuberta, Nat. Commun. **12**, 382 (2021).

[5] L. Chen, Q. Xu, M. Wood, and R. Reano, Optica **1**, 112 (2014).

[6] S. Abel, F. Eltes, J. Ortmann, A. Messner, P. Castera, T. Wagner, D. Urbonas, A. Rosa, A. Gutierrez, D. Tulli, P. Ma, B. Baeuerle, A. Josten, W. Heni, D. Caimi, L. Czornomaz, A. Demkov, J. Leuthold, P. Sanchis, and J. Fompeyrine, Nat. Mater. **18**, 42 (2019).

[7] J.-X. Guo, W.-W. Chen, H.-S. Chen, Y.-N. Zhao, F. Dong, W.-W. Liu, and Y. Zhang, Adv. Opt. Mater. **9**, 2002146 (2021).

[8] S. Pal, L.-T. Hsu, H.-Y. Sun, S.-H. Teng, V. Dwij, E. Palladino, Y.-F. Nie, S. John, S. Prabhu, A. Grünebohm, and J. Briscoe, Nat. Commun. **16**, 7940 (2025).

[9] W. Merz, Phys. Rev. **95**, 690 (1954).

[10] W. Merz, Phys. Rev. **76**, 1221 (1949).

[11] K. Choi, M. Biegalski, Y. Li, A. Sharan, J. Schubert, R. Uecker, P. Reiche, Y. Chen, X. Pan, V. Gopalan, L.-Q. Chen, D. Schlom, and C. Eom, Science **306**, 1005 (2004).

[12] H. Lu, C.-W. Bark, D. E. de los Ojos, J. Alcala, C. Eom, G. Catalan, and A. Gruverman, Science **336**, 59 (2012).

[13] Y. Jiang, E. Parsonnet, A. Qualls, W. Zhao, S. Susarla, D. Pesquera, A. Dasgupta, M. Acharya, H. Zhang, T. Gosavi, C. Lin, D. Nikonov, H. Li, I. Young, R. Ramesh, and L. Martin, Nat. Mater. **21**, 779 (2022).

[14] K. Sun, H. Ma, W. Xia, P. Suo, W. Zhang, Y. Zou, X. Lin, S. Zhang, Y. Guo, and G. Ma, J. Phys. Chem. Lett. **13**, 9355–9362 (2022).

[15] M. Buzzi, M. Först, R. Mankowsky, and A. Cavalleri, Nat. Rev. Mater. **3**, 299 (2018).

[16] A. Zong, B. Nebgen, S.-C. Lin, J. Spies, and M. Zuerch, Nat. Rev. Mater. **8**, 224 (2023).

[17] F. Chen, Y. Zhu, S. Liu, Y. Qi, H. Y. Hwang, N. C. Brandt, J. Lu, F. Quirin, H. Enquist, P. Zalden, T. Hu, J. Goodfellow, M. J. Sher, M. C. Hoffmann, D. Zhu, H. Lemke, J. Glownia, M. Chollet, A. R. Damodaran, J. Park, Z. Cai, I. W. Jung, M. J. Highland, D. A. Walko, J. W. Freeland, P. G. Evans, A. Vailionis, J. Larsson, K. A. Nelson, A. M. Rappe, K. Sokolowski-Tinten, L. W. Martin, H. Wen, and A. M. Lindenberg, Phys. Rev. B **94**, 180104 (2016).

[18] A. Subedi, Phys. Rev. B **92**, 214303 (2015).

[19] T. Nova, A. Disa, M. Fechner, and A. Cavalleri, Science **364**, 1075 (2019).

[20] X. Li, T. Qiu, J.-H. Zhang, E. Baldini, J. Lu, A. Rappe, and K. A. Nelson, Science **364**, 1079 (2019).

[21] R. Mankowsky, A. von Hoegen, M. Först, and A. Cavalleri, Phys. Rev. Lett. **118**, 197601 (2017).

[22] C. Lian, Z. Ali, H. Kwon, and B. Wong, J. Phys. Chem. Lett. **10**, 3402 (2019).

[23] C. Paillard, E. Torun, L. Wirtz, J. Íñiguez, and L. Bellaiche, Phys. Rev. Lett. **123**, 087601 (2019).

[24] C.-C. Song, Q. Yang, X.-B. Liu, H. Zhao, C. Zhang, and S. Meng, J. Phys. Chem. Lett. **14**, 576 (2023).

[25] Q. Yang and S. Meng, Phys. Rev. Lett. **133**, 136902 (2024).

[26] L. P. Hoang, D. Pesquera, G. N. Hinsley, R. Carley, L. Mercadier, M. Teichmann, E. M. Unterleutner, D. Knez, M. Dienstleder, S. Ganguly, T. C. Asmara, G. Merzoni, S. Parchenko, J. Schlappa, Z. Yin, J. M. Caicedo Roque, J. Santiso, I. Spasojevic, C. Carinan, T.-L. Lee, K. Rossnagel, J. Zegenhagen, G. Catalan, I. A. Vartanyants, A. Scherz, and G. Mercurio, Nat. Commun. **16**, 7966 (2025).

[27] X.-C. Wang, J. Ekström, A. Bengtsson, A. Jarnac, A. Jurgilaitis, V.-T. Pham, D. Kroon, H. Enquist, and J. Larsson, Phys. Rev. Lett. **124**, 105701 (2020).

[28] A. Schellekens, K. Kuiper, R. de Wit, and B. Koopmans, Nat. Commun. **5**, 4333 (2014).

[29] S.-H. Zhou, C.-H. Bao, B.-S. Fan, H. Zhou, Q.-X. Gao, H.-Y. Zhong, T.-Y. Lin, H. Liu, P. Yu, P.-Z. Tang, S. Meng, W.-H. Duan, and S.-Y. Zhou, Nature **614**, 75 (2023).

[30] R. Cohen, Nature **358**, 136 (1992).

[31] I. Kaminow and W. Johnston, Phys. Rev. **160**, 519 (1967).

[32] A. Karvounis, F. Timpu, V. V. Vogler-Neuling, R. Savo, and R. Grange, Adv. Optical Mater. **8**, 2001249 (2020).

[33] M. Cardona, Phys. Rev. **140**, A651 (1965).

[34] A. Sabbah and D. Riffe, Phys. Rev. B **66**, 165217 (2002).

[35] Y.-S. Xu, Z.-L. Ni, Y.-Z. Liu, B. Ortiz, Q.-W. Deng, S. Wilson, B.-H. Yan, L. Balents, and L. Wu, Nat. Phys. **18**, 1470 (2022).

[36] S. Wemple, M. Didomenico, and I. Camlibel, J. Phys. Chem. Solids **29**, 1797 (1968).

[37] A. Rubano, C. Aruta, U. S. d. Uccio, F. M. Granozio, L. Marrucci, T. Günter, T. Fink, M. Fiebig, and D. Paparo, Phys. Rev. B **88**, 245434 (2013).

[38] Z. Lv, Q. Yuan, J. Chen, and R. Li, ACS Photonics **12**, 185 (2025).

[39] J. Wang, Z. Liu, Q.-X. Wang, F. Nie, Y.-N. Chen, G. Tian, H. Fang, B. He, J.-R. Guo, L.-M. Zheng, C.-J. Li, W.-M. Lü, and S.-S. Yan, Adv. Sci. **11**, 2401657 (2024).

[40] J. Shi, C. Heide, H. Xu, Y. Shen, M. Henstridge, I. Sedwick, A. Mangu, X. Peng, S. Zhang, M. Trigo, T. Heinz, J. Li, K. Nelson, E. Baldini, J. Zhou, S. Ghimire, D. Reis, and A. Lindenberg, Adv. Mater. **37**, e10524 (2025).

[41] M. Kwaaitaal, D. Lourens, C. Davies, and A. Kirilyuk, Sci. Rep. **14**, 24956 (2024).

[42] M. Wong, Z. Zhang, Z. Liu, and K. A. Nelson, Phys. Rev. B **114**, 034309 (2026).

[43] M. Lejman, G. Vaudel, I. C. Infante, P. Gemeiner, V. E. Gusev, B. Dkhil, and P. Ruello, Nat. Commun. **5**, 4301 (2014).